\documentclass[10pt,letterpaper]{article}
\usepackage[margin=1in]{geometry}
\usepackage{amsmath,amssymb,amsthm}
\usepackage{xcolor}
\definecolor{darkblue}{HTML}{103F70}
\usepackage[colorlinks,allcolors=black,linkcolor=darkblue,urlcolor=darkblue,
  citecolor=darkblue,bookmarksnumbered=true,bookmarksdepth=2,
  bookmarksopen=true,bookmarksopenlevel=2,pdfdisplaydoctitle=true,
  pdftitle={Parallel Exact All-Pairs Shortest Paths}]{hyperref}

\makeatletter
\newenvironment{resulttable}
  {\par\addvspace{\intextsep}\noindent\begin{minipage}{\linewidth}\def\@captype{table}}
  {\end{minipage}\par\addvspace{\intextsep}}
\makeatother

\newcounter{algorithm}
\newtheorem{theorem}{Theorem}[section]
\newtheorem{lemma}[theorem]{Lemma}
\newtheorem{claim}[theorem]{Claim}
\newtheorem{conclusion}[theorem]{Conclusion}

\newtheorem{corollary}[theorem]{Corollary}
\newtheorem{observation}[theorem]{Observation}
\theoremstyle{definition}
\newtheorem{definition}[theorem]{Definition}
\theoremstyle{plain}
\newcommand{\recall}[2]{\par\medskip\noindent\textbf{#1.} \textit{#2}\par\medskip}
\newcommand{\hd}[1]{\par\medskip\noindent\textbf{#1.}\enspace}
\newcommand{\Ot}{\widetilde O}

\newif\ifshowchat
\showchattrue
\AtBeginDocument{\ifshowchat\hypersetup{citecolor=black,linkcolor=black,urlcolor=black}\fi}

\newcommand{\chat}[1]{%
  \ifshowchat
    \ifinner\else\par\nobreak\smallskip\fi
    \begingroup\small\color{red}\hypersetup{citecolor=red,linkcolor=red}%
    \noindent\textsf{\textbf{[Chat]}}\enspace #1%
    \ifinner\else\par\fi
    \endgroup
  \fi}

\makeatletter
\renewcommand{\l@section}[2]{\addvspace{4pt}\begingroup
  \bfseries\@dottedtocline{1}{0em}{2.1em}{#1}{#2}\endgroup}
\renewcommand{\l@subsection}{\@dottedtocline{2}{2.1em}{2.9em}}
\makeatother

\hypersetup{pdfauthor={Gur Lifshitz}}
\newif\iftournaments
\tournamentsfalse

\begin{document}
\begin{center}
  {\LARGE\bfseries Parallel Exact All-Pairs Shortest Paths\par}
  \medskip
  \renewcommand{\thefootnote}{\fnsymbol{footnote}}
  {\large Gur Lifshitz\footnote[1]{\texttt{gurlifshitz@gmail.com}}\par}
  {\small Tel Aviv University, Israel\par}
\end{center}
\begin{abstract}
We give a deterministic CREW PRAM algorithm for exact all-pairs shortest
paths that works for both directed and undirected graphs, with real
(possibly negative) edge weights. On a graph with $n$ vertices
and $m$ edges, it uses $O(nm\log^3 n)$ work and $O(\log^3 n)$ depth.
It detects negative cycles and otherwise returns all pairwise distances
and a shortest-path tree from every vertex.
This answers a question of Manoharan and Ramachandran~\cite{MR25} by reducing
the depth for all-pairs shortest paths below $n^{1/3}$ while retaining
$\Ot(nm)$ work.
In particular, we compute transitive closure in polylogarithmic time
with $O(nm)$ processors, meeting a goal set by Ullman and Yannakakis~\cite{UY} in 1991.
For directed graphs, our work bound for constructing one shortest-path
tree per source is optimal up to polylogarithmic factors in the
path-comparison model.
\end{abstract}


\section{Introduction}\label{sec:intro}
We study the parallel complexity of exact \emph{all-pairs shortest paths}
(APSP) in graphs with real edge weights. Given a graph $G=(V,E)$
with $n$ vertices and $m$ edges, the goal is to compute the distance
from $u$ to $v$ for every ordered pair $(u,v)\in V^2$, or to detect a
negative cycle if one exists. We represent each undirected edge by two
oppositely directed edges of the same weight.

In the sequential setting, Johnson's algorithm~\cite{Johnson} with
Fibonacci heaps~\cite{FT} solves APSP in $O(nm+n^2\log n)$ time.
Recently, Kawarabayashi, Kohara, and Masuda~\cite[Corollary~8]{KKM26}
gave a deterministic $O(nm)$-time algorithm in the
comparison-addition model. This matches the time needed to scan the
graph once per source.

We study APSP on a concurrent-read, exclusive-write parallel random
access machine (CREW PRAM). In each synchronous step, several processors
may read the same memory cell, but at most one may write to it. The
\emph{work} is the total number of operations across all processors,
and the \emph{depth} is the number of parallel steps. We add and
compare weights at unit cost.

A direct parallelization of Johnson's algorithm gives $\Ot(nm)$
work and $O(n)$ depth.\footnote{We use $\Ot(\cdot)$ to suppress factors
polylogarithmic in $n$.} After reweighting, we can run Dijkstra's
algorithm~\cite{Dij59} from all $n$ sources simultaneously using the
CREW PRAM implementation of Brodal, Tr\"aff, and Zaroliagis~\cite{BTZ98}.
The initial reweighting and negative-cycle detection fit within the same
bounds with high probability~\cite{BHK}.

Combining the algorithm of Han, Pan, and Reif~\cite{HPR97} with Takaoka's
min-plus product~\cite{Tak92} gives $O\bigl(n^3\big/\sqrt{\log n/\log\log n}\bigr)$ work
and $O(\log^2 n)$ depth on an exclusive-read, exclusive-write (EREW) PRAM.
Karczmarz and Sankowski~\cite{KS} gave a
deterministic tradeoff between work and depth that takes the number
of edges into account. For any $1\le k\le n$, their
algorithm uses
\[
    \Ot\bigl(nm+(n/k)^3\bigr)\text{ work}
    \qquad\text{and}\qquad
    \Ot(k)\text{ depth}.
\]
Choosing $k=(n^2/m)^{1/3}$ gives $\Ot(nm)$ work and
$\Ot((n^2/m)^{1/3})$ depth. Choosing $k$ polylogarithmic in $n$
brings the work bound back to $\Ot(n^3)$, regardless of $m$.

\newtheorem*{mrquestion}{Question~\cite{MR25}}
\begin{mrquestion}
Can we solve exact APSP in $\Ot(nm)$ work and depth below $n^{1/3}$?
\end{mrquestion}

We ask a stronger question.
\emph{Can we solve exact APSP deterministically in $\Ot(nm)$ work and
\mbox{polylogarithmic depth}?}

\hd{Transitive closure}
The same question arises for a simpler problem. The \emph{transitive
closure} of a directed graph records, for every ordered pair $(u,v)$,
whether $v$ is reachable from $u$. To compute it using APSP, give
each edge unit weight and keep exactly the pairs at finite distance.

In 1991, Ullman and Yannakakis~\cite{UY} sought an $\mathsf{NC}$
algorithm for all-pairs reachability using about $nm$ processors.
This would give $\Ot(nm)$ work and polylogarithmic depth.
In Section~9 of the same paper, they asked whether their techniques
extend to shortest paths with arbitrary edge weights.

With $\Ot(nm)$ work, the randomized algorithm of Ullman and
Yannakakis~\cite{UY} computes the transitive closure in
$\Ot(n/\sqrt m)$ depth. Applying the deterministic APSP algorithm of
Karczmarz and Sankowski~\cite{KS} to the same problem reduces the depth
to $\Ot((n^2/m)^{1/3})$ at the same work bound.

Repeated Boolean matrix squaring~\cite{UY} gives $O(\log^2 n)$ depth.
Since the matrix multiplication exponent satisfies
$\omega\le 9/4$~\cite{Ope26,Pass26}, this approach uses
$O(n^{9/4+\varepsilon})$ work for any fixed $\varepsilon>0$.

\subsection{Our results}\label{sec:results}

We answer the question affirmatively for both problems. Our deterministic
APSP algorithm uses $O(nm)$ processors and runs in $O(\log^3 n)$
parallel steps (Table~\ref{tab:apsp}).

\newcommand{\MainResult}{Let $G=(V,E)$ be a graph with $n$ vertices,
$m$ edges, and real edge weights. A deterministic CREW PRAM algorithm
solves APSP on $G$ or detects a negative cycle, using
\[
   O\bigl(nm\log^3 n\bigr)\text{ work}
   \qquad\text{and}\qquad
   O(\log^3 n)\text{ depth}.
\]}
\begin{theorem}[All-pairs shortest paths]\label{thm:main}
\MainResult
\end{theorem}
When there is no negative cycle, we also obtain the minimum number of edges
on a shortest path for each reachable pair. These counts allow
us to reconstruct shortest-path trees in parallel.

\begin{corollary}[Shortest-path trees]\label{cor:shortest-path-trees}
If $G$ has no negative cycle, the algorithm of Theorem~\ref{thm:main}
can also return a shortest-path tree from every source within the same
work and depth bounds.
\end{corollary}

\begin{resulttable}
\centering
\small
\renewcommand{\arraystretch}{1.22}
\begin{tabular*}{\linewidth}{@{\extracolsep{\fill}}lcc@{}}
\hline
\textbf{Algorithm} & \textbf{Work} & \textbf{Depth} \\ \hline
Johnson~\cite{Johnson,FT} & $O(nm+n^2\log n)$ & --- \\
Kawarabayashi, Kohara, and Masuda~\cite{KKM26} & $O(nm)$ & --- \\ \hline
Parallel Johnson (Randomised)~\cite{Johnson,BTZ98,BHK} & $\Ot(nm)$ & $O(n)$ \\
Han, Pan, and Reif with Takaoka~\cite{HPR97,Tak92} & $O\bigl(n^3\big/\sqrt{\log n/\log\log n}\bigr)$ & $O(\log^2 n)$ \\
Karczmarz and Sankowski~\cite{KS} & $\Ot(nm+n^3/k^3)$ & $\Ot(k)$ \\
\textbf{This paper} (Theorem~\ref{thm:main}) & $O(nm\log^3 n)$ & $O(\log^3 n)$ \\ \hline
\end{tabular*}
\caption{APSP in directed graphs with real edge weights. The first two
rows give sequential times.
The tradeoff holds for $1\le k\le n$.}
\label{tab:apsp}
\end{resulttable}

With unit edge weights, Theorem~\ref{thm:main} meets the all-pairs
goal of Ullman and Yannakakis~\cite{UY}.

\begin{corollary}[Transitive closure]\label{cor:tc}
A deterministic CREW PRAM computes the transitive closure of an
$n$-vertex directed graph with $m$ edges using $O(nm)$ processors,
$O(nm\log^3 n)$ work and $O(\log^3 n)$ depth.
\end{corollary}

At polylogarithmic depth, our work bound improves on the $9/4$ exponent
of Boolean matrix squaring for $m\le n^{5/4-\varepsilon}$ (Table~\ref{tab:tc}).

\begin{resulttable}
\centering
\small
\renewcommand{\arraystretch}{1.22}
\begin{tabular*}{\linewidth}{@{\extracolsep{\fill}}lcc@{}}
\hline
\textbf{Algorithm} & \textbf{Work} & \textbf{Depth} \\ \hline
Ullman and Yannakakis (Randomised)~\cite{UY} & $\Ot(nm+n^3/k^2)$ & $\Ot(k)$ \\
Karczmarz and Sankowski~\cite{KS} & $\Ot(nm+n^3/k^3)$ & $\Ot(k)$ \\
Boolean matrix squaring~\cite{UY,Ope26,Pass26} & $O(n^{9/4+\varepsilon})$ & $O(\log^2 n)$ \\
\textbf{This paper} (Corollary~\ref{cor:tc}) & $O(nm\log^3 n)$ & $O(\log^3 n)$ \\ \hline
\end{tabular*}
\caption{Transitive closure in directed graphs. Both tradeoffs hold for $1\le k\le n$, and $\varepsilon>0$ is
fixed.}
\label{tab:tc}
\end{resulttable}

\hd{Optimality in the path-comparison model}
In this model, we access edge weights only by comparing the weights of
two walks. We allow empty walks and can compare or concatenate two
walks in constant time~\cite{KKM26}. Karger, Koller, and Phillips~\cite{KKP93}
proved that constructing one shortest-path tree per source in a directed
graph requires $\Omega(nm)$ comparisons in the worst case.

\newcommand{\PathComparisonResult}{In the path-comparison model, a deterministic CREW PRAM detects a
negative cycle and otherwise returns a shortest-path tree
from every source using $O(nm\log^3 n)$ work and $O(\log^3 n)$ depth.
For directed graphs, the work is optimal up to \mbox{polylogarithmic factors}.}
\begin{corollary}[Path comparisons, Section~\ref{sec:path-comparison}]\label{cor:path-comparison}
\PathComparisonResult
\end{corollary}

\paragraph{Technical overview.}
Our algorithm proceeds in $O(\log n)$ phases.
At the beginning of each phase, we know the distances between
all pairs that admit a shortest path of at most $H$ hops.
Our goal is to double this hop bound.

Consider a shortest path from $s$ to $t$ consisting of more
than $H$ and at most $2H$ hops, and let $r$ be the vertex
reached after exactly $H$ hops.
Since both parts of the path are shortest paths of at most
$H$ hops, we already know $d(s,r)$ and $d(r,t)$.
Thus, if we knew $r$, we could compute
$d(s,t)=d(s,r)+d(r,t)$ with a single addition.
Trying all possible choices of $r$ for every pair $(s,t)$
would require $O(n^3)$ work.

\paragraph{Searching for many targets at once.}
Fix a source $s$.
Observe that if $r$ is the right choice for $t$, then it is
also the right choice for every vertex $u$ along the shortest
path from $r$ to $t$.
Indeed, for every such vertex,
\[
    d(s,u)=d(s,r)+d(r,u).
\]
This suggests searching for all targets that share the same
intermediate vertex $r$ simultaneously.

To this end, for every vertex $r$, we construct a tree $T_r$
rooted at $r$ that contains a shortest path from $r$ to every
vertex reachable from $r$ by a shortest path of at most $H$
hops.
These trees are shared by all sources.

Suppose that two trees $T_r$ and $T_{r'}$ contain a common
vertex $u$, and that the route from $s$ to $u$ through $r$
is shorter than the one through $r'$.
Then we can rule out $r'$ as a candidate for $u$.
More importantly, the same comparison rules out $r'$ for
every descendant of $u$ in $T_{r'}$.

A similar observation was used by Bernstein and
Nanongkai~\cite{BN} in their distributed APSP algorithm
and by Brodnik et al.~\cite{BGP} in their modification
of the Floyd--Warshall algorithm.

\paragraph{Searching the trees in parallel.}
The challenge is to exploit this observation while keeping
both the work and the depth small.
Traversing the trees from top to bottom may require
$\Theta(H)$ sequential steps.
On the other hand, comparing the routes to every vertex
in every tree simultaneously may require $\Theta(n^2)$
work for a single source.

To overcome this difficulty, we use Euler tours.
The useful property of an Euler tour is that every contiguous
interval of the tour induces a connected subtree.
Thus, by comparing routes at the root of this subtree,
we may discard the entire interval with a single comparison.

For a fixed source $s$, we start with one interval per tree,
consisting of its entire Euler tour.
In each iteration, we process all current intervals across all trees
in parallel. We group them by the roots of their corresponding subtrees.
Within each group, we compare the routes from $s$ to the common root
and retain all intervals belonging to the winning tree.
We then split each surviving interval into two halves
and proceed to the next iteration.
After $O(\log n)$ iterations, every remaining interval
consists of a single vertex.

\paragraph{Bounding the work.}
For a fixed $s$, how many intervals can survive one iteration of
comparing routes at all interval roots?
Here an interval is a contiguous segment of an Euler tour, and its
root is the root of the subtree it induces.

Fix a vertex $u$. All intervals whose corresponding subtrees are rooted
at $u$ belong to the same group. \textbf{Only one tree wins at $u$.}
However, several intervals of the winning tree may survive.

The key observation is that $u$ appears at most $1+\deg_G^+(u)$ times
in the Euler tour of the winning tree. The surviving intervals are
disjoint. $u$ can be the root of at most that many of them.
Thus, even though a different tree may win at each vertex,
the total number of surviving intervals across all trees
is at most
\[
    \sum_{u\in V}(1+\deg_G^+(u))=n+m.
\]

Using parallel sorting, each iteration of comparing routes takes $O(m\log n)$
work and $O(\log n)$ depth per source.
With $O(\log n)$ iterations per phase and $O(\log n)$ phases, we obtain
the desired $O(m\log^3 n)$ work per source. Processing all sources in
parallel takes $O(nm\log^3 n)$ total work and $O(\log^3 n)$ depth.

\subsection{Related work}\label{sec:related}

\hd{Parallel single-source shortest paths}
Parallel SSSP has been extensively studied, both for real edge
weights~\cite{BHK,KNS26,HLLZ26} and for integer edge
weights~\cite{CF23,RHMGZ23,FHLRS25,ABPS26}.

\hd{Approximate APSP on a PRAM}
For graphs with nonnegative edge weights, $(1+\varepsilon)$-approximate
APSP has also been studied extensively. The following bounds hold
for any fixed $0<\varepsilon<1$.
On directed graphs with integer edge weights in $[1,W]$, the deterministic
parallel version of Zwick's algorithm~\cite{Zwi02,EN22} uses
$\Ot(n^\omega\log(2W))$ work. For $W=n^{O(1)}$, this gives
$\Ot(n^\omega)$ work and polylogarithmic depth.
On undirected graphs with arbitrary nonnegative weights, approximate
APSP takes $\Ot(nm)$ work and polylogarithmic depth by running a single-source algorithm from
each vertex in parallel~\cite{FL18,Li20,RGHZL22}.

\hd{Min-plus matrix multiplication}
In graphs without negative cycles, repeated squaring reduces APSP
to $O(\log n)$ min-plus matrix products~\cite{AVW26}.

\begingroup
\spaceskip=.302em plus .14em minus .108em
\looseness=-1
For real inputs, Alman and Vassilevska Williams~\cite{AVW26}
gave sequential algorithms for min-plus multiplication and APSP without
negative cycles in $O(n^{2.998})$ expected time. Chan et al.~\cite{CIMY26}
gave a deterministic $O(n^{2.9997})$-time algorithm for APSP. Recently, Liu~\cite{Liu26}
reported a deterministic $O(n^{2.8549})$ time bound for \mbox{both problems}.\par
\endgroup

\hd{AI use}
We worked with Astra~6.3 on the central ideas of the proof. We also used
AI to identify related work and to revise the manuscript.
The authors take full responsibility for the contents of this paper.

\section{Preliminaries}\label{sec:prelim}
\label{sec:invariant-prelim}
\hd{Distances and hops}
Let $G=(V,E)$ be a directed graph with $n$ vertices,
$m=|E|$ edges, and edge weights $w:E\to\mathbb R$.
We assume that $G$ has no isolated vertices, so $m=\Omega(n)$.
Each edge traversal counts as one \emph{hop}.
We write $uv$ for the edge from $u$ to $v$. In a directed tree $T$,
$T[u,v]$ denotes the path from $u$ to $v$ and $T[u]$ the subtree
rooted at $u$, including $u$ and all its descendants.

Let $d(u,v)$ be the infimum of the lengths of all walks from $u$ to
$v$, possibly $\pm\infty$, and let $d_H(u,v)$ be the minimum length
of such a walk using at most $H$ hops.

\hd{Shortest paths}
When $d(u,v)$ is finite, let $h(u,v)$ be the minimum number of hops
among walks of weight $d(u,v)$ from $u$ to $v$. We call any walk
attaining both minima a \emph{shortest path}. We use $\infty$ when
the required walk or path does not exist.

\begin{observation}\label{obs:prefix}
Every subpath of a shortest path is a shortest path between its endpoints.
\end{observation}
\begin{proof}
Consider a shortest path from $s$ to $t$. Replacing its subpath from
$v$ to $u$ by a lighter path or one of equal weight with fewer hops
would give the same improvement from $s$ to $t$, a contradiction.
\end{proof}

\section{The APSP Algorithm}\label{sec:roadmap}
We start with $H=1$ and double $H$ until $H\ge n-1$.
At each step we maintain a table $\widetilde d_H$ satisfying
\[
\begin{aligned}
\widetilde d_H(u,v)&=d_H(u,v)
    &&\text{if there is no negative cycle and } h(u,v)\le H,\\
\widetilde d_H(u,v)&\ge d_H(u,v)
    &&\text{otherwise.}
\end{aligned}
\]
Each finite entry records the weight and hop count of a walk of at most $H$ hops.
In the first case the count is $h(u,v)$.\footnote{As in Bernstein and Nanongkai's definition of $H$-hop
accuracy~\cite{BN}, we require exact distances only for pairs with $h(u,v)\le H$.} Both values are zero on the diagonal.

\newcommand{\DoubleResult}{Given $\widetilde d_H$ for $1\le H<n$, a deterministic
CREW PRAM computes $\widetilde d_{2H}$ in $O(nm\log^2 n)$ work
and $O(\log^2 n)$ depth.}
\begin{theorem}[Hop doubling]\label{thm:double}
\DoubleResult
\end{theorem}

For $H=1$, we use the edge weights off the diagonal, with one hop
per edge. After $O(\log n)$ doublings, $H$ covers every
shortest path. Section~\ref{sec:negative-cycles} shows how to detect
a negative cycle from the~final~table.

We now explain one doubling, assuming there is no negative cycle.

\paragraph{Min-plus product.}
Fix $s,t$ with $H<h(s,t)\le 2H$.
Let $r^*$ be the vertex at hop $H$ on the chosen shortest path from $s$ to $t$.
By Observation~\ref{obs:prefix}, both subpaths are shortest,
so $h(s,r^*)=H$ and $h(r^*,t)\le H$.~Thus
\[
 d(s,t)=\min_{r\in V}\{\widetilde d_H(s,r)+\widetilde d_H(r,t)\}.
\]
Every sum is at least $d(s,t)$, and $r^*$ attains equality since
$\widetilde d_H$ is exact for both $(s,r^*)$ and $(r^*,t)$.
If we knew $r^*$, we could compute $d(s,t)$ with a single addition.
Evaluating this min-plus product by trying all triples $(s,r,t)$ would
take $n^3$ additions. The challenge is to find $r^*$.

\subsection{Constructing shortest-path trees}\label{sec:construct-trees}
For every $u$ on the path from $r^*$ to $t$, the path from
$s$ to $u$ through $r^*$ is shortest by \mbox{Observation~\ref{obs:prefix}. Thus}
\[
 d(s,u)=\widetilde d_H(s,r^*)+\widetilde d_H(r^*,u).
\]

This suggests using one search to find targets that share the same $r^*$.

\begin{definition}[Targets through $r$]\label{def:targets}
For each $s,r\in V$, let $X_r(s)$ be the set of all vertices $u$
with $H<h(s,u)\le 2H$ for which a shortest path from $s$ to $u$
reaches $r$ after exactly $H$ hops. If several such $r$ exist for
the same pair $(s,u)$, we choose the one with the lowest ID.
\end{definition}

\begin{observation}\label{obs:disjoint-targets}
For each $s\in V$, $X_r(s)\cap X_{r'}(s)=\emptyset$ whenever $r\ne r'$. Hence
\[
  \sum_{r\in V}|X_r(s)| = \left|\bigcup_{r\in V} X_r(s)\right| \le n.
\]
\end{observation}

For every $u\in X_r(s)$, we have $h(r,u)\le H$ and hence
$\widetilde d_H(r,u)=d(r,u)$.
This motivates us to construct, for each $r\in V$, an outgoing tree $T_r$
rooted at $r$ that contains every $u$ with $h(r,u)\le H$.
For every $u\in T_r$, the path $T_r[r,u]$ must have weight
$\widetilde d_H(r,u)$. We claim that we can construct all these trees in parallel.

\newcommand{\TreeResult}{Given $\widetilde d_H$, we can construct all $n$ trees $T_r$
in $O(nm\log n)$ total work and $O(\log n)$ depth.
For every $u\in T_r$, the path $T_r[r,u]$ has weight $\widetilde d_H(r,u)$
and the stored hop count.}
\begin{lemma}[Tree construction, Appendix~\ref{app:tree}]\label{lem:tree}
\TreeResult{}
$T_r$ contains every $u$ with $h(r,u)\le H$.
\end{lemma}

Our construction, described in Appendix~\ref{app:tree}, is similar to
that of Cao, Fineman, and Russell~\cite{CFR}.

\subsection{Searching the trees in parallel}\label{sec:parallel-search}
Having built $T_r$, we still do not know which vertices belong to $X_r(s)$.
If we did, we could simply set
\[
  \widetilde d_{2H}(s,u)
  \gets \widetilde d_H(s,r)+\widetilde d_H(r,u)
  = d(s,u)
  \qquad\text{for every }u\in X_r(s).
\]

For a fixed source $s$, there are at most $n$ targets, yet each target $t$
may appear in all $n$ trees. Searching all $n$ trees for every source
could again take $n^3$ work. In Lemma~\ref{lem:search}, we show how to
find $r^*$ for each pair $(s,t)$ without checking $t$ in every tree $T_r$.

\newcommand{\SearchResult}{Given $\widetilde d_H$ and the trees $T_r$,
a deterministic CREW PRAM computes $\widetilde d_{2H}$
in $O(nm\log^2 n)$ work and $O(\log^2 n)$ depth.}
\begin{lemma}[Tree search, Section~\ref{sec:euler-search}]\label{lem:search}
\SearchResult
\end{lemma}

Suppose we compare the routes from $s$ to $u$ through $r$ and $r'$
and find that the route through $r$ is shorter. This immediately rules
out $r'$ for $u$. But if $u$ has a thousand descendants in $T_{r'}$,
the same comparison rules out $r'$ for all of them, without a single
comparison at any of those vertices.

\begin{observation}\label{obs:prune}
Let $u\in T_r\cap T_{r'}$. If
\[
  \widetilde d_H(s,r)+\widetilde d_H(r,u)
  < \widetilde d_H(s,r')+\widetilde d_H(r',u),
\]
then $T_{r'}[u]$ (the subtree of $T_{r'}$ with root $u$) contains no vertex of $X_{r'}(s)$.\footnote{Brodnik, Grgurovi\v{c}, and Po\v{z}ar~\cite{BGP} use a similar
observation to prune subtrees in Floyd--Warshall, and Bernstein and
Nanongkai~\cite{BN} use it to filter messages in distributed APSP.}
\end{observation}

This follows from Observation~\ref{obs:prefix}.
We say that $r$ \emph{wins at $u$} if the route through $r$ is the shortest
of those compared at $u$.
At which vertices should we compare routes to save the most work?

\paragraph{Intuition: What if all trees were paths?}
Assume first that each $T_r$ is a path rooted at $r$.
Then the vertices of $X_r(s)$ form a subpath starting immediately after $r$.
We run binary search on all paths~in~parallel.

Split each $T_r$ into an upper half closer to $r$ and a lower half
starting at the middle vertex $v_r$. When several paths share a midpoint,
we compare the routes from $s$ to that midpoint through their roots.
Only one of these roots wins.
\begin{list}{\labelitemi}{\setlength{\topsep}{2pt}\setlength{\itemsep}{2pt}\setlength{\parsep}{0pt}}
\item \textbf{If $r$ wins at $v_r$} (or no comparison is needed),
we recurse on both halves in parallel. A root we did not compare
at $v_r$ may still give a shorter route.
\item \textbf{If $r$ loses at $v_r$}, we discard the lower half by
Observation~\ref{obs:prune} and recurse only on the upper half.
\end{list}

For a fixed source $s$, at most $n$ lower halves survive each iteration,
one per midpoint. But if we always keep the upper half of every
interval, the number of intervals can grow from one iteration to the next.
We therefore group \emph{both upper and lower halves} by their first
vertex and keep only the winner in each group.

With one winner per vertex, \emph{at most $n$ intervals survive each
iteration across all $n$ paths}. Each splits into at most two halves, so
$2n$ comparisons of route lengths suffice in the next iteration.

For each source, sorting the halves by their first vertex~\cite{Cole}
and selecting the winners take $O(n\log n)$ work and $O(\log n)$ depth
per iteration. Halving the intervals gives $O(\log n)$ iterations.
Processing all sources in parallel thus takes $O(n^2\log^2 n)$ work
and $O(\log^2 n)$ depth.

\subsection{Searching the Euler tours}\label{sec:euler}
On a path, every interval is connected. Can we list the vertices of $T_r$
so that every interval forms a subtree?

The key idea is to use an \emph{Euler tour} of $T_r$, which traverses
each edge exactly twice. Moreover, every interval of the tour forms a
connected subtree of $T_r$. We use these subtrees to generalize our binary
search from paths to trees.

\begin{definition}[Euler tour decomposition]\label{def:representative}
Let $T$ be a tree on $n$ vertices rooted at $r$, and let
$(v_1,\ldots,v_{2n-1})$ be an Euler tour of $T$ starting at $r$.

An \emph{Euler tour decomposition} of $T$ is a rooted tree
of intervals of the tour, defined as follows.
\begin{list}{\labelitemi}{\setlength{\topsep}{2pt}\setlength{\itemsep}{2pt}\setlength{\parsep}{0pt}}
    \item The root is the interval $[1,2n-1]$.
    \item The two children of each interval of length at least
    two are its first and second halves, whose lengths differ
    by at most one.
    \item The leaves are the intervals $[i,i]$ for
    $1\le i\le 2n-1$.
\end{list}

The \emph{representative} of an interval $[i,j]$ is the root
of the subtree of $T$ induced by $\{v_i,\ldots,v_j\}$.
\end{definition}

\begin{lemma}[\cite{TV}]\label{lem:tours}
Given a rooted tree on $n$ vertices, a deterministic CREW PRAM can
compute an Euler tour decomposition and its representatives in
$O(n\log n)$ work and $O(\log n)$ depth.
\end{lemma}

On a path we compared routes at the first vertex of each interval.
On a tour we compare them at the representative, which is an ancestor
of every vertex in the interval. Several disjoint intervals of the same
tour may have the same representative $u$. If $r$ wins at $u$, we keep
all such intervals of $T_r$.

\paragraph{The algorithm.}
We compute the Euler tour decomposition of each $T_r$ once
using Lemma~\ref{lem:tours}. We run the searches for all sources in parallel.
Fix a source $s$.

Initially, we set $\widetilde d_{2H}(s,u)\gets\infty$ for every $u\in V$.
Assign one processor to each pair $(s,r)$. If $\widetilde d_H$
records exactly $H$ hops from $s$ to $r$, the processor starts with
the entire Euler tour of $T_r$ as a single interval. Otherwise, it stays idle.

For $u\in T_r$, the route from $s$ to $u$ through $r$ follows the walk
recorded for $(s,r)$ and then $T_r[r,u]$. By Lemma~\ref{lem:tree}, its
weight is
\[
    \widetilde d_H(s,r)+\widetilde d_H(r,u)
\]
and its hop count is the sum of the two stored hop counts.
We prefer smaller weight, then fewer hops. If both tie, we choose the
root with the lowest ID, as in Definition~\ref{def:targets}.

Each iteration consists of the following three steps.

\medskip
\noindent\begin{minipage}{\linewidth}
\hrule
\smallskip
\refstepcounter{algorithm}\label{alg:euler-search}
\noindent\textbf{Algorithm~\thealgorithm}\quad Parallel search on Euler tours\par
\smallskip
\hrule
\begin{enumerate}
\setlength{\itemsep}{2pt}
\setlength{\parsep}{0pt}
\item \textbf{Group.} Group the intervals by their representative $u$.
\item \textbf{Compare.} In parallel for each group, compare the routes
to $u$ using Cole's parallel sort~\cite{Cole}. Keep
\emph{all intervals of the winning root} in that group.
\item \textbf{Split.} Halve each surviving interval of length at least two.
If any interval was split, go back to Step~1. Otherwise, return the
winners from this iteration.
\end{enumerate}
\hrule
\end{minipage}
\medskip

Once all searches finish, we update all rows in parallel. For each
$u\ne s$ with a winner, we store the weight and hop count of the winning
route in $\widetilde d_{2H}(s,u)$. Finally, we set
\[
  \widetilde d_{2H}\gets
  \min\{\widetilde d_{2H},\widetilde d_H\},
\]
where the minimum is taken entrywise, breaking ties by fewer hops.

We now provide intuition for why the algorithm works. We defer all
formal proofs to Section~\ref{sec:euler-search}.

\paragraph{Why we find $r^*$.}
Follow any occurrence of $t$ in the tour of $T_{r^*}$. In every iteration,
the representative $u$ of its interval lies on $T_{r^*}[r^*,t]$.
By Observation~\ref{obs:prefix}, the route through $r^*$ is shortest
at every vertex on this path. Thus $r^*$ wins at $u$ and the interval
containing this occurrence of $t$ survives.
After $O(\log n)$ iterations, the surviving interval consists
of $t$ alone, so $r^*$ wins at $t$ itself.

\paragraph{Counting intervals.}
On a path, at most one interval survived at each vertex $u$. In an
Euler tour, $u$ can represent both halves of an interval, and this
can happen again in the next iteration.

\begin{claim}\label{clm:width}
Fix a source $s$ and an iteration. If $r$ wins at $u$, at most
$1+\deg^+_{T_r}(u)$ intervals with \mbox{representative $u$}~survive.
\end{claim}

All surviving intervals with representative $u$ belong to the tour of
$T_r$. In that tour, $u$ appears exactly $1+\deg^+_{T_r}(u)$ times.
Since the intervals are disjoint, each occurrence of $u$ can belong
to at most one of them.

\begin{conclusion}\label{con:width}
For each source, at most $n+m$ intervals survive any iteration.
\end{conclusion}

Each surviving interval contributes at most two to the next iteration.
Thus we process at most $2(n+m)$ intervals per source in each of
$O(\log n)$ iterations.

We have yet to account for the depth of choosing a winner. Suppose
every tree we search has an interval with the same representative $u$.
Choosing the winner at $u$ then means finding the minimum of up to $n$
route lengths, which takes $O(\log n)$ depth. We find all winners in
parallel, so the $O(\log n)$ iterations take $O(\log^2 n)$ depth in total.
The work for all sources
is $O(nm\log n)$ per iteration and $O(nm\log^2 n)$ overall~(Section~\ref{sec:search-work}).

\subsection{Detecting negative cycles}\label{sec:negative-cycles}
Throughout the paper, we assume that $G$ has no negative cycle unless
stated otherwise. Here we show
how to check this assumption using the final table and how to recover
a negative cycle if one exists.

If $G$ has no negative cycle, the table contains all distances once
$H\ge n-1$. By the triangle inequality,
\[
  \widetilde d_H(s,v)
  \le \widetilde d_H(s,u)+w(uv)
  \qquad\text{for every }s\in V\text{ and }uv\in E.
\]
A negative cycle $C$ must violate one of these inequalities.
Indeed, take $s$ on $C$. Since we kept the diagonal zero,
chaining the inequalities in row $s$ once around $C$ would give
\[
  0=\widetilde d_H(s,s)
  \le \widetilde d_H(s,s)+\sum_{uv\in C} w(uv)<0.
\]

We check all $nm$ inequalities in parallel and report a negative
cycle if any fails. This takes $O(nm)$ work and $O(\log n)$ depth.
Together with the $O(\log n)$ doublings of Theorem~\ref{thm:double},
this proves Theorem~\ref{thm:main}. If all tests pass, we apply
Lemma~\ref{lem:tree} once more. Each $T_r$ now contains every vertex
reachable from $r$, proving~Corollary~\ref{cor:shortest-path-trees}.

\hd{Returning a cycle}
Order the edges arbitrarily and use binary search to find the first
prefix containing a negative cycle. Every such cycle uses the last
edge $uv$ of this prefix. Removing $uv$ leaves a path from $v$ to $u$
of weight less than $-w(uv)$ in the preceding prefix. We find a shortest
path there by Corollary~\ref{cor:shortest-path-trees} and append $uv$.
The binary search costs an extra factor of $O(\log n)$ in work and depth.

\section{Analysis of the Parallel Search}\label{sec:euler-search}
In this section we analyze Algorithm~\ref{alg:euler-search} and
prove Lemma~\ref{lem:search}, restated below.

\recall{Lemma~\ref{lem:search}}{\SearchResult}

We first prove correctness for a fixed source $s$ and then bound the
depth and work for~all~sources.

\subsection{Correctness}\label{sec:following}
\begin{claim}\label{clm:search-correctness}
For every $t\in V$,
\[
\begin{aligned}
\widetilde d_{2H}(s,t)&=d_{2H}(s,t)
    &&\text{if there is no negative cycle and } h(s,t)\le 2H,\\
\widetilde d_{2H}(s,t)&\ge d_{2H}(s,t)
    &&\text{otherwise.}
\end{aligned}
\]
In the first case, the stored hop count is $h(s,t)$.
\end{claim}
\begin{proof}
Every route considered by the algorithm is a walk of at most $2H$ hops,
proving the inequality.
For $h(s,t)\le H$, the claim follows from setting
$\widetilde d_{2H}\gets\min\{\widetilde d_H,\widetilde d_{2H}\}$.

Fix $t$ with $H<h(s,t)\le 2H$, and let $r^*$ be the root for which
$t\in X_{r^*}(s)$. By Observation~\ref{obs:prefix}, $h(s,r^*)=H$ and
$h(r^*,t)\le H$. Thus we search $T_{r^*}$, and $t\in T_{r^*}$ by
Appendix~\ref{app:tree}. The entries for $(s,r^*)$ and $(r^*,t)$
are exact, so the route through $r^*$ is a shortest path from $s$ to $t$.

Follow any occurrence of $t$ in the tour of $T_{r^*}$. In each iteration,
the vertices of its interval form a connected subtree containing $t$.
Thus its representative $u$ lies on $T_{r^*}[r^*,t]$. By
Observation~\ref{obs:prefix}, the route through $r^*$ to $u$ is a
shortest path from $s$ to $u$.

If another root $r$ won at $u$, its route would have the same weight
and hop count, and $r$ would have a lower ID than $r^*$. Following
this route to $u$ and then $T_{r^*}[u,t]$ would give a shortest path
from $s$ to $t$ that reaches $r$ after exactly $H$ hops, contradicting
the choice of $r^*$ in Definition~\ref{def:targets}.

Thus $r^*$ wins at $u$ in every iteration, and the interval containing $t$
survives until the last iteration. In the last iteration, the interval consists
of $t$ alone, so the final update stores $d(s,t)$ and $h(s,t)$.
\end{proof}

\subsection{Depth and work}\label{sec:search-work}
\recall{Claim~\ref{clm:width}}{Fix a source $s$ and an iteration. If $r$ wins at $u$, at most
$1+\deg^+_{T_r}(u)$ intervals with \mbox{representative $u$}~survive.}
\begin{proof}
After Step~2 of each iteration, all surviving intervals with
representative $u$ belong to the tour of
$T_r$. The current intervals of this tour are disjoint, since we start
with one interval and only discard or split intervals. Thus each surviving
interval with representative $u$ contains a distinct occurrence of $u$.
The tour visits $u$ once on arrival and once on return from each child,
for a total of $1+\deg^+_{T_r}(u)$ occurrences.
\end{proof}

\recall{Conclusion~\ref{con:width}}{For each source, at most $n+m$ intervals survive any iteration.}
\begin{proof}
Each child of $u$ in $T_r$ uses a distinct outgoing edge of
$u$ in $G$. Thus, even though a different root may win at each vertex,
by Claim~\ref{clm:width} the total number of surviving intervals is at most
\[
  \sum_{u\in V}\bigl(1+\deg_G^+(u)\bigr)=n+m.\qedhere
\]
\end{proof}

\begin{conclusion}\label{con:iteration-intervals}
Each iteration processes $O(m)$ intervals for every source $s$.
\end{conclusion}
\begin{proof}
We start with at most $n$ intervals per source. Each surviving interval
contributes at most two to the next iteration, so Conclusion~\ref{con:width}
bounds the number of intervals per source by $2(n+m)=O(m)$.
\end{proof}

\begin{claim}\label{clm:iteration-depth}
For a fixed source $s$, each iteration of Algorithm~\ref{alg:euler-search}
takes $O(\log n)$ depth using $O(m)$ processors.
\end{claim}
\begin{proof}
Assign one processor to each of the $O(m)$ intervals from
Conclusion~\ref{con:iteration-intervals}.
\begin{enumerate}
\setlength{\itemsep}{2pt}\setlength{\parsep}{0pt}\setlength{\topsep}{2pt}
\item[1--2.] \textbf{Group and compare.} A single parallel sort~\cite{Cole}
orders the intervals first by representative $u$ and then by the order on routes
from Section~\ref{sec:euler}. The first processor in each
group writes the winning root. The others read it to decide whether
to keep their intervals.
\item[3.] \textbf{Split.} Each processor contributes zero, one or two
intervals to the next iteration. A prefix sum~\cite{Ble} assigns them
disjoint positions, and a parallel reduction checks whether any
interval was split.
\end{enumerate}
The sort, prefix sum and reduction each have $O(\log n)$ depth and
use a linear number of processors. All other operations take constant depth.
\end{proof}

\begin{conclusion}\label{con:search-bounds}
The search for all sources takes $O(\log^2 n)$ depth and
$O(nm\log^2 n)$ work.
\end{conclusion}
\begin{proof}
By Lemma~\ref{lem:tours}, computing all $n$ Euler tour decompositions
in parallel takes $O(\log n)$ depth and $O(n^2\log n)$ work.
Setting all entries of $\widetilde d_{2H}$ to $\infty$, selecting
the tours to search and updating the table after the last iteration
take $O(1)$ depth and $O(n^2)$ work in total.

Each tour has at most $2n-1$ positions, so halving gives $O(\log n)$
iterations. By Claim~\ref{clm:iteration-depth}, running all $n$ searches in parallel takes $O(\log^2 n)$ depth using $O(nm)$
processors, for a total of $O(nm\log^2 n)$ work.
\end{proof}

\section{The Path-Comparison Model}\label{sec:path-comparison}
In this section we prove Corollary~\ref{cor:path-comparison}.
The key observation is that whenever our algorithm adds the weights
of two walks, the first walk ends where the second begins.
Thus the sum is the weight of a single walk.

\recall{Corollary~\ref{cor:path-comparison}}{\PathComparisonResult}

\begin{proof}
For each finite entry $\widetilde d_H(s,u)$, we store a walk from $s$ to $u$
of that weight and its hop count. For $H=1$, we use single edges and the
empty walk at each vertex.

When we compare routes through different roots in
Section~\ref{sec:euler}, we need the sum
\[
    \widetilde d_H(s,r)+\widetilde d_H(r,u).
\]
We follow the stored walk from $s$ to $r$ and then the one from $r$ to $u$. We can now compare the
resulting walks from $s$ to $u$ and keep the winning walk if it improves
the old entry. We break ties as before using hop counts and vertex IDs.

Both tree construction and negative-cycle detection compare
$\widetilde d_H(s,u)+w(uv)$ with $\widetilde d_H(s,v)$.
We append $uv$ to the stored walk from $s$ to $u$ and compare it with
the stored walk from $s$ to $v$. Thus all comparisons give the same
answers as in the original algorithm.

We represent each new walk by two pointers, one to each of the two
walks that form it~\cite{KKM26}. Creating this representation and
comparing two walks each take constant work and depth, preserving the bounds of
Theorem~\ref{thm:main} and Corollary~\ref{cor:shortest-path-trees}.

On directed graphs, Karger, Koller, and Phillips~\cite{KKP93} proved
that constructing these trees requires $\Omega(nm)$ comparisons in
the worst case. Even in parallel, each comparison
contributes one unit of work.
\end{proof}

\begingroup
\small
\phantomsection

\endgroup

\appendix
\section[Constructing the Trees]{Constructing the Trees (Proof of Lemma~\ref{lem:tree})}\label{app:tree}
We closely follow the approach of Cao, Fineman, and Russell~\cite{CFR}
for reconstructing shortest-path trees from distance labels, with minor
changes to handle inexact labels.

For each $r\in V$, we construct an outgoing tree $T_r$ rooted at $r$
using the edges of $G$. We write $T_r[r,u]$ for the path from $r$ to
$u$ in this tree.

Each finite entry $\widetilde d_H(r,u)$ records the weight and
hop count of a walk from $r$ to $u$ of at most $H$ hops.

\recall{Lemma~\ref{lem:tree}}{\TreeResult{}
$T_r$ contains every $u$ with $h(r,u)\le H$.}

\subsection{Algorithm}
We construct all trees in parallel. Fix a root $r$. We choose parents by comparing
entries in row $r$. Since our entries need not all be exact, even a
vertex with a finite entry may have no parent. We therefore need to
find which parent chains reach $r$.

\medskip
\noindent\begin{minipage}{\linewidth}
\hrule
\smallskip
\refstepcounter{algorithm}\label{alg:tree-construction}
\noindent\textbf{Algorithm~\thealgorithm}\quad Constructing $T_r$ from $\widetilde d_H$\par
\smallskip
\hrule
\begin{enumerate}
\setlength{\itemsep}{2pt}
\setlength{\parsep}{0pt}
\item \textbf{Choose parents.} For each edge $vu$ with finite entries
for $(r,v)$ and $(r,u)$, check whether
\[
   \widetilde d_H(r,v)+w(vu)=\widetilde d_H(r,u)
\]
and whether the stored hop count increases by one from $v$ to $u$.
For each $u$, choose any such $v$ as its parent, if one exists.

\item \textbf{Find roots.} Give each vertex a pointer to its parent,
or to itself if it has no parent. In each round, if $u$ points
to $v$ and $v$ points to $x$, redirect $u$ to $x$.
Apply this update simultaneously to all vertices. Repeat this pointer
doubling for $\log H$ rounds.

\item \textbf{Extract $T_r$.} Keep the vertices whose pointers now
point to $r$, including $r$ itself. For each of these vertices with
a parent, keep the original edge chosen in Step~1.
\end{enumerate}
\hrule
\end{minipage}
\medskip

\subsection{Correctness}
\begin{claim}
$T_r$ is an outgoing tree rooted at $r$. For every $u\in T_r$,
the path $T_r[r,u]$ has weight $\widetilde d_H(r,u)$ and the stored hop count.
\end{claim}
\begin{proof}
Since following a parent decreases the stored hop count by one, the chosen
edges form a forest of height at most $H$. Thus, after $\log H$ rounds of
pointer doubling, Step~3 extracts exactly the tree rooted at $r$. The weight
and hop count of each path follow directly from the conditions in Step~1.
\end{proof}

\begin{claim}
Every $u$ with $h(r,u)\le H$ belongs to $T_r$.
\end{claim}
\begin{proof}
We argue by induction on $h(r,u)$. The case $u=r$ is immediate.

Take a shortest path from $r$ to $u$ with $h(r,u)$ hops.
Every prefix is shortest and uses at most $H$ hops, so the table is
exact at every vertex along this path. In particular, the last edge
passes the test in Step~1. Thus $u$ has a parent.

For \emph{any} chosen parent $v$, appending
$vu$ to the walk recorded for $(r,v)$ gives a walk to $u$ of weight $d(r,u)$
in $h(r,u)$ hops. A lighter prefix to $v$, or one of the same weight
with fewer hops, would give the same improvement at $u$. Hence
$h(r,v)=h(r,u)-1$. By induction, $v$ belongs to $T_r$, and hence so does $u$.
\end{proof}

\subsection{Depth and work}
\begin{claim}
Constructing $T_r$ takes $O(\log n)$ depth using $O(m)$ processors.
\end{claim}
\begin{proof}
We use one processor per edge in Step~1 and one per vertex in Steps~2 and~3.
\begin{enumerate}
\setlength{\itemsep}{2pt}
\setlength{\parsep}{0pt}
\item \textbf{Choose parents.} Test all edges in parallel. Use Cole's parallel sort~\cite{Cole} to group
the incoming edges of each vertex $u$, placing those that pass the test first.
If the first edge in a group passes, its processor writes the parent.
The sort takes $O(\log n)$ depth.
\item \textbf{Find roots.} Each round reads the old pointers and writes the new ones into
a separate array in constant depth. There are $\log H$ rounds.
\item \textbf{Extract $T_r$.} The same processors test their final
pointers and retain the corresponding parent edges in constant depth.\qedhere
\end{enumerate}
\end{proof}

Constructing all $n$ trees in parallel takes $O(\log n)$ depth and $O(nm\log n)$ total work.

\end{document}